\documentclass[
  aps,
  prmaterials,
  reprint,
  superscriptaddress,
  longbibliography,
  floatfix,
  showkeys
]{revtex4-2}
\usepackage[T1]{fontenc}
\usepackage{lmodern}
\usepackage{amsmath,amssymb}
\usepackage{graphicx}
\usepackage{booktabs,tabularx}
\usepackage{array}
\usepackage{microtype}
\usepackage[hidelinks]{hyperref}
\graphicspath{{figures/}}
\newcommand{\EF}{E_{\mathrm F}}

\newcommand{\Nmat}{110}
\begin{document}
\title{Interpretable prediction of intrinsic spin Hall conductivity 
in~Pt-containing~crystals~using~structural~and~electronic~descriptors}

\author{Ziyuan Yu}
\affiliation{Key Laboratory for Liquid--Solid Structural Evolution and Processing of Materials, Ministry of Education, Shandong University, Jinan 250061, China}

\author{Lei Shen}
\email{shenlei@nus.edu.sg}
\affiliation{Department of Mechanical Engineering, National University of Singapore, 117575 Singapore}

\author{Ying Zhang}
\affiliation{Department of Electrical and Computer Engineering, National University of Singapore, 117576 Singapore}

\author{Yao Liu}
\email{liuyao@sdu.edu.cn}
\affiliation{Key Laboratory for Liquid--Solid Structural Evolution and Processing of Materials, Ministry of Education, Shandong University, Jinan 250061, China}
\affiliation{Shandong Key Laboratory of Metamaterial and Electromagnetic Manipulation Technology, Jinan 250061, China}

\author{Lishu Zhang}
\email{lishu.zhang@sdu.edu.cn}
\affiliation{Key Laboratory for Liquid--Solid Structural Evolution and Processing of Materials, Ministry of Education, Shandong University, Jinan 250061, China}
\date{\today}

\begin{abstract}
Two values of the electronic density of states (DOS) calculated without
spin--orbit coupling capture much of the variation in intrinsic spin Hall
conductivity (SHC) across 110 nonmagnetic Pt-containing crystals. We train random
forests to predict the log-transformed magnitude of the largest SHC tensor
component at the Fermi level. In repeated nested cross-validation, the total and
Pt-$d$ DOS yield $R^2=0.566$ when sampled at the Fermi level and $0.819$ when
sampled 0.2~eV above it. A model using all 63 descriptors reaches $R^2=0.863$. In
a separate analysis, we rank 95 metals with entire structural prototypes held out.
Of the ten metals with the largest reference SHC, six appear in the top ten of a
24-descriptor DOS model and four in that of the full model. Conventional DOS data
can thus help prioritize materials for spin--orbit-coupled transport calculations.
\end{abstract}

\keywords{spin Hall conductivity; Pt-containing crystals; random forest; electronic structure; nested cross-validation; SHAP}
\maketitle

\section{Introduction}
Platinum efficiently converts a charge current into a transverse spin current
through the spin Hall effect~\cite{sinova2015,manchon2019}. In Pt-based materials,
changes in crystal structure can enhance the spin Hall conductivity
(SHC)~\cite{ji2026}, while disorder and interface properties also influence the
efficiency of spin transport in
devices~\cite{zhu2021,mchugh2024,bheemarasetty2026,chen2026}. Here we focus on the
bulk intrinsic SHC, which spans orders of magnitude even among nonmagnetic
crystals that all contain Pt. For materials screening, the challenge is to
identify which of these compounds warrant a detailed transport calculation.
Conventional band structures and densities of states (DOS) are already available
for many crystals~\cite{jain2013}. Can they help rank spin Hall materials even
when the underlying calculations omit spin--orbit coupling (SOC)?

The intrinsic SHC depends on electronic states on both sides of the Fermi level.
Although the spin Berry curvature is integrated over occupied states, the
curvature of an occupied band depends on its coupling to other bands, including
unoccupied ones~\cite{sinova2015,guo2008}. In Pt, SOC lifts near-degeneracies of
$d$ bands and opens gaps along nodal lines, producing regions of large spin Berry
curvature~\cite{guo2008,zhang2021,cardias2026}. The spectral weight just above the
Fermi level may therefore help identify crystals with nearby states available for
mixing. How much can be learned from the DOS alone is less clear. The DOS counts
states at a given energy but contains no explicit information about their
locations in momentum space or the matrix elements that govern the sign and weight
of each contribution. Contributions of opposite sign can
cancel~\cite{tanaka2008,xu2025}.

High-throughput calculations have mapped the SHC of more than 20,000 nonmagnetic
crystals~\cite{zhang2021} and extended the search to two-dimensional
materials~\cite{zhou2025,li2026screening}. These efforts have enabled models that
predict SHC from composition and crystal structure~\cite{zhao2024} and active
learning schemes that select candidates for further calculations~\cite{kale2025}.
For bulk crystals, Zhang \textit{et al.} improved predictions by combining crystal
structures with images of bands calculated without SOC~\cite{zhang2025}. How much
of that gain can be traced to specific energies and orbitals remains unclear.
Another challenge is that seemingly informative features can reflect the
composition of a dataset. For example, Mahshook and Banerjee found that the
fraction of $p$ valence electrons correlated with Pt content in the training data
for a composition-based model~\cite{mahshook2026}.

We ask how much of the variation in SHC can be recovered from just two quantities,
the total DOS and its Pt-$d$ contribution. By restricting the comparison to
\Nmat{} Pt-containing crystals, we remove the distinction between compounds with
and without Pt while retaining variations in Pt concentration and local
environment. Following Zhang \textit{et al.}~\cite{zhang2025}, we target the
largest absolute SHC tensor component at the Fermi level. We compare four groups
of physically defined descriptors on identical cross-validation
splits~\cite{zhangling2018}. We use Shapley additive explanations
(SHAP)~\cite{lundberg2017,lundberg2020,zhong2022} to analyze predictions for
held-out crystals. The leading DOS features lie just above the Fermi level. We
test this observation by changing the energy at which the two DOS values are
sampled while keeping the target fixed at the Fermi level. Sampling 0.2~eV above
it brings the two-input model close to the full model in predictive accuracy.

Accurate predictions across metals and gapped crystals can still leave the ranking
of metals uncertain. We therefore evaluate the ranking of the 95 metals separately
and test whether it transfers to structural prototypes absent from
training~\cite{li2025ood}. CaAlPt and SrSnPt illustrate the limits of this
approach. They share a structural prototype and have similar values of both DOS
descriptors at $\EF+0.2$~eV, yet their SHC magnitudes differ by a factor of 2.38.
Finally, we calculate SHC tensors for selected compounds outside the training set
to assess the predicted ordering of LuAlPt and TaSiPt and to identify the dominant
spin current in PrGaPt as a function of energy.

\section{Methods}
\label{sec:methods}

\subsection{Dataset, target, and descriptors}
We studied 110 Pt-containing crystals using Fermi-level intrinsic
spin Hall conductivity (SHC) tensors from the nonmagnetic reference
calculations of Zhang \textit{et al.}~\cite{zhang2021}. The source
database used a full-potential local-orbital method, automated
Wannierization, and Kubo linear response with spin--orbit coupling (SOC). We obtained the corresponding structures,
bands, orbital projections, and densities of states (DOS) from Materials
Project~\cite{jain2013} and processed them with pymatgen~\cite{ong2013}.
The electronic descriptors were derived from calculations without SOC.
For crystal $i$, the scalar response is the largest absolute SHC
tensor component at the Fermi level,
\begin{equation}
s_i = \max_{a,b,c\in\{x,y,z\}}
      \left|\sigma^c_{ab,i}(E_{\mathrm F})\right|.
\label{eq:target}
\end{equation}
The indices $a$ and $b$ denote the spin-current and electric-field directions, respectively, and $c$ denotes the spin polarization in the reference tensor frame. We express conductivity in units of $\sigma_0=(\hbar/e)\,\mathrm{S\,cm^{-1}}$. The SHC magnitudes include zero and span several orders of magnitude, so we fit
\begin{equation}
y_i=\log_{10}\!\left(1+\frac{s_i}{\sigma_0}\right).
\label{eq:transform}
\end{equation}
The tensor calculation gives the identity and sign of the dominant
component.

\begin{figure*}[!tp]
\centering
\includegraphics[width=\textwidth]{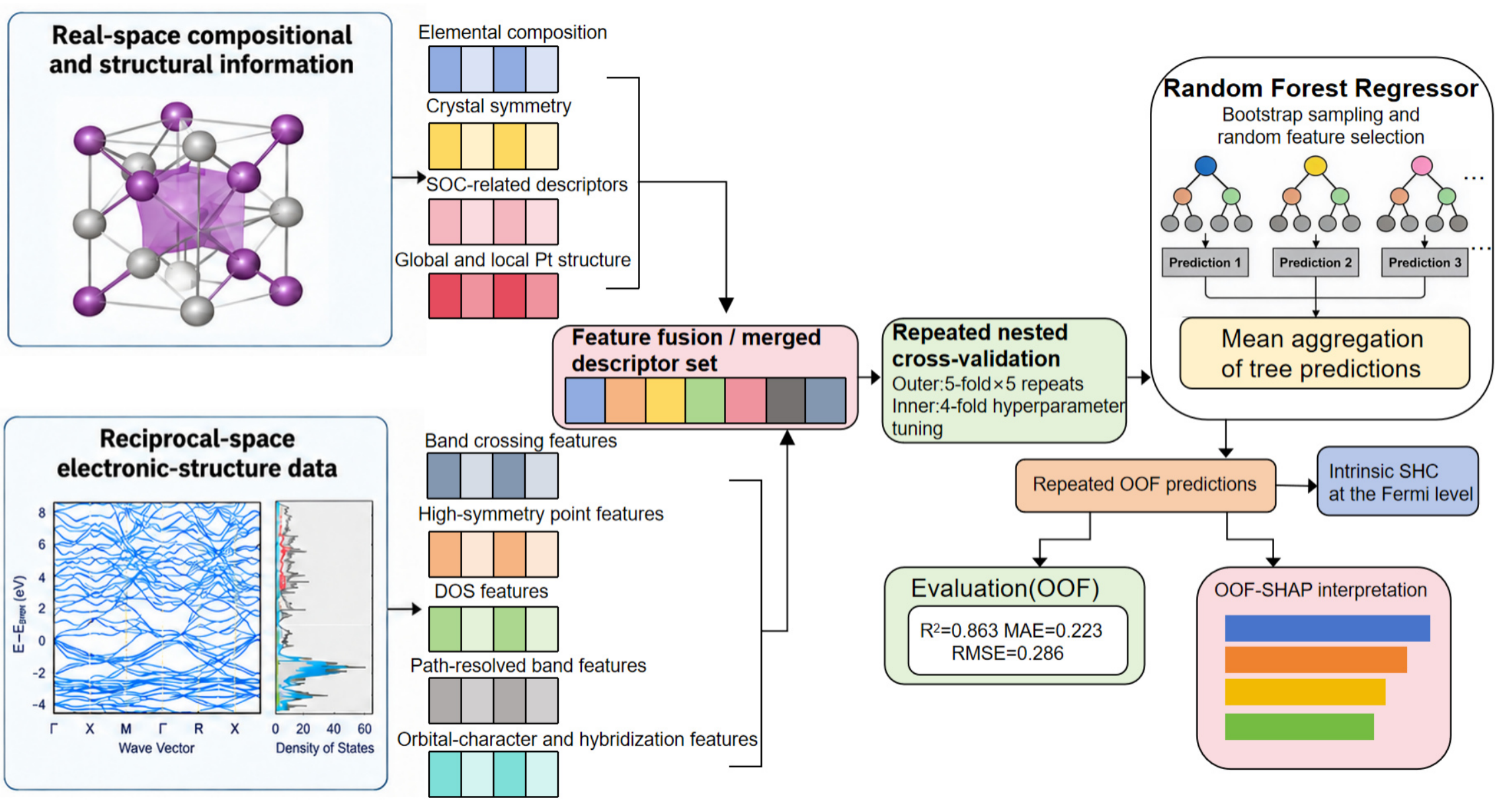}
\caption{Prediction of the intrinsic SHC from structural and electronic
descriptors. Repeated nested cross-validation yields out-of-fold (OOF)
predictions and SHAP attributions for each crystal. We average the five
predictions for each crystal before scoring the logarithmic target in
Eq.~\eqref{eq:transform}. The tree schematic illustrates the random
forest. Bootstrap sampling is a tuned hyperparameter.}
\label{fig:workflow}
\end{figure*}

We represented each crystal by 63 descriptors in four groups
(Table~\ref{tab:groups} and Fig.~\ref{fig:workflow}). Structural and
compositional descriptors characterize the crystal and local Pt environment,
while the band and orbital descriptors summarize states, crossings, and
orbital character near the Fermi level~\cite{ward2018,borysov2018}.
The total and Pt-$d$ DOS were sampled every 0.1~eV from
$E_{\mathrm F}-0.5$ to $E_{\mathrm F}+0.5$~eV and normalized per atom and
per Pt atom, respectively. The path-resolved descriptors characterize the
most active high-symmetry path segments. Dataset construction and
descriptor definitions are given in the Supplemental Material.

\begin{table*}[!tp]
\centering
\caption{Descriptor groups used in the regression and ablation analyses.}
\label{tab:groups}
\small
\begin{tabular*}{\textwidth}{@{\extracolsep{\fill}}l r l@{}}
\toprule
Group & Count & Information represented \\
\midrule
Real space & 14 & \shortstack[l]{Composition, atomic properties, symmetry,\\volume, and local Pt structure} \\
Band and orbital & 20 & \shortstack[l]{Near-Fermi crossings, band counts and separations,\\slopes, and orbital weights} \\
DOS & 24 & \shortstack[l]{Total and Pt-$d$ DOS near $E_{\mathrm F}$,\\Pt-$d$ fraction, and asymmetry} \\
Path resolved & 5 & \shortstack[l]{Summaries of the most active\\high-symmetry path segments} \\
\midrule
Full representation & 63 & \shortstack[l]{Combined structural and\\electronic descriptors} \\
\bottomrule
\end{tabular*}
\end{table*}

\subsection{Model training, validation, and interpretation}
We used shuffled five-fold outer cross-validation with five repeats
and four-fold inner cross-validation for hyperparameter selection
by root-mean-square error (RMSE)~\cite{varma2006}. Median imputation,
scaling where applicable, and regression were fitted within the
corresponding training folds using scikit-learn~\cite{pedregosa2011}.
We averaged the five out-of-fold (OOF) predictions for each crystal on
the logarithmic scale and computed $R^2$, mean absolute error (MAE),
and RMSE from the 110 material-level pairs. We used the random
forest~\cite{breiman2001} for ablation and interpretation because it
performed comparably to the best candidate estimator and supported
TreeSHAP analysis. Estimator comparisons and the prototype-held-out
evaluation are provided in the Supplemental Material.

We independently tuned random forests using individual descriptor
groups and with individual groups omitted, under the same splits and
search budget as the full model. A paired bootstrap over crystals gave
95\% intervals for performance differences conditional on the fitted
OOF predictions~\cite{efron1993}. We computed TreeSHAP attributions for
the held-out crystals in each outer fold~\cite{lundberg2017,lundberg2020}.
For descriptor $j$, global importance is
\begin{equation}
 I_j=\frac{1}{N}\sum_{i=1}^{N}
     \left|\frac{1}{5}\sum_{r=1}^{5}\phi_{ij}^{(r)}\right|,
 \label{eq:importance}
\end{equation}
where $N=110$ and $\phi_{ij}^{(r)}$ is the signed attribution for crystal
$i$ in repeat $r$. We therefore average the signed attributions for
each crystal before taking their magnitudes.

\subsection{First-principles reference calculations}
For the comparison with materials outside the training cohort, we
refitted the random forest on all 110 crystals. Our first-principles
references were computed from SOC-inclusive density-functional
calculations with VASP and the PBE functional
\cite{kresse1996vasp,perdew1996pbe}. We used Wannier90 to construct the
Wannier Hamiltonians and evaluated the intrinsic SHC in WannierBerri
with the Qiao formulation~\cite{pizzi2020wannier,qiao2018shc,tsirkin2021wannierberri}.
The zero-temperature, zero-frequency response was calculated with a
Lorentzian broadening of 0.05~eV. For PrGaPt (mp-1101824), we used the
nonmagnetic reference with Pr $4f$ electrons treated as core states
and compared the SHC tensors on $120^3$ and $144^3$ integration meshes.
The computational settings and band-interpolation checks for PrGaPt
are given in the Supplemental Material.

\section{Results and discussion}
\label{sec:results}

\subsection{Predictive performance on held-out crystals}
\label{sec:performance}

\begin{figure}[tb]
\centering
\includegraphics[width=\columnwidth]{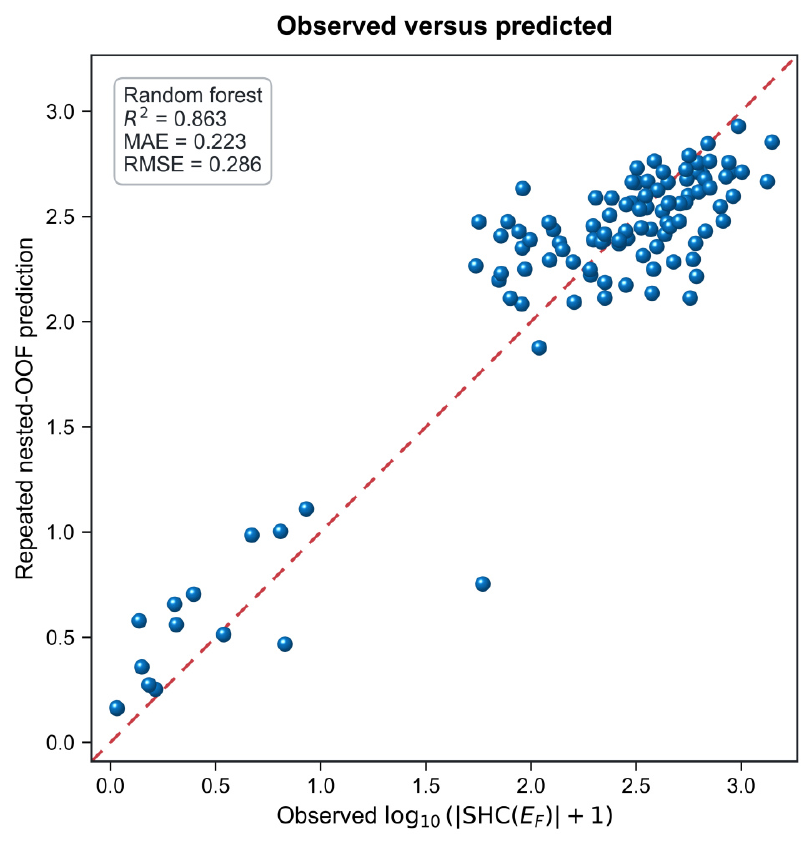}
\caption{Observed and predicted logarithmic SHC magnitudes for the 110 crystals. Each point pairs the observed target in Eq.~\eqref{eq:transform} with the mean of five out-of-fold (OOF) predictions for the same crystal. The dashed line indicates parity. The inset gives the metrics for these 110 pairs.}
\label{fig:parity}
\end{figure}

\begin{figure}[tb]
\centering
\includegraphics[width=\columnwidth]{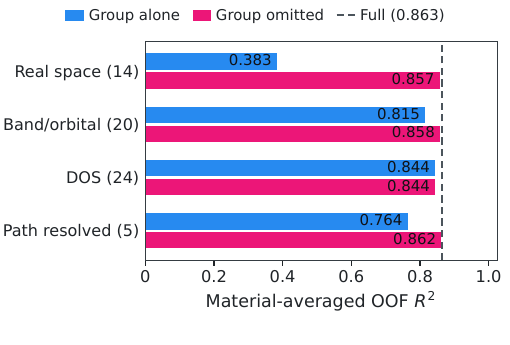}
\caption{Predictive performance by descriptor group. Blue bars give $R^2$ for a random forest trained with the indicated group alone. Magenta bars give $R^2$ after removing that group and retraining. Parentheses give the number of descriptors. The dashed line marks the full model ($R^2=0.863$). All scores use repeat-averaged OOF predictions for the same 110 crystals.}
\label{fig:ablation}
\end{figure}

With all 63 descriptors, the random forest gives $R^2=0.863$, a mean absolute error (MAE) of $0.223$, and a root-mean-square error (RMSE) of $0.286$ on the logarithmic SHC target [Fig.~\ref{fig:parity}]. These scores use the mean of five out-of-fold predictions for each of the 110 crystals. Materials with low and high SHC generally occupy distinct regions of the parity plot. The predicted range is narrower than the observed range. The model overestimates some intermediate responses and underestimates several of the largest. This compression can affect the ordering of candidates near the upper end of the SHC distribution.

The 110 crystals comprise 95 metals and 15 gapped crystals. We retained both
classes in the training folds and evaluated the ranking of the 95 metals
separately. Under shuffled cross-validation, the full model gives a Spearman rank
correlation of 0.608 within this subset. Training and test folds can still share
structural prototypes. We therefore repeated the analysis with all 52 prototype
groups kept intact in both the outer and inner folds (Supplemental Material,
Sec.~S3).

When entire prototypes are held out, the full model gives a rank correlation of
0.541 and the model using 24 DOS descriptors gives 0.505. The two rankings differ
near the top of the list. Of the ten metals with the largest reference SHC
magnitudes, four appear in the top ten of the full model and six in that of the
DOS model (Supplemental Table~S5). Thus the model with the higher overall rank
correlation recovers fewer of the strongest responses in this comparison.

\subsection{Predictive information in the four descriptor groups}
\label{sec:ablation}

Each electronic descriptor group alone predicts SHC more accurately than the 14 composition and structure descriptors ($R^2=0.383$). The 24 DOS descriptors give the highest single-group score ($R^2=0.844$), followed by the 20 band and orbital descriptors (0.815) and the five path-resolved descriptors (0.764) [Fig.~\ref{fig:ablation}]. Adding electronic information to the structural descriptors yields a similar progression. The combination of structure and band/orbital descriptors gives $R^2=0.836$, which increases to 0.862 on adding DOS.

The effect of removing one group depends on how much information the others retain. Omitting the real-space, band/orbital, DOS, or path-resolved descriptors gives $R^2=0.857$, 0.858, 0.844, and 0.862, respectively. DOS gives the largest drop (0.019), yet the other groups together reach the same score as DOS alone. Similarly, path descriptors predict well on their own, but adding them to the other 58 descriptors changes $R^2$ by only 0.001. These point estimates indicate that the electronic descriptor groups carry overlapping information about the response. The small score differences are descriptive.

\subsection{Density of states and band crossings in the fitted model}
\label{sec:importance}

\begin{figure*}[!t]
\centering
\includegraphics[width=\textwidth]{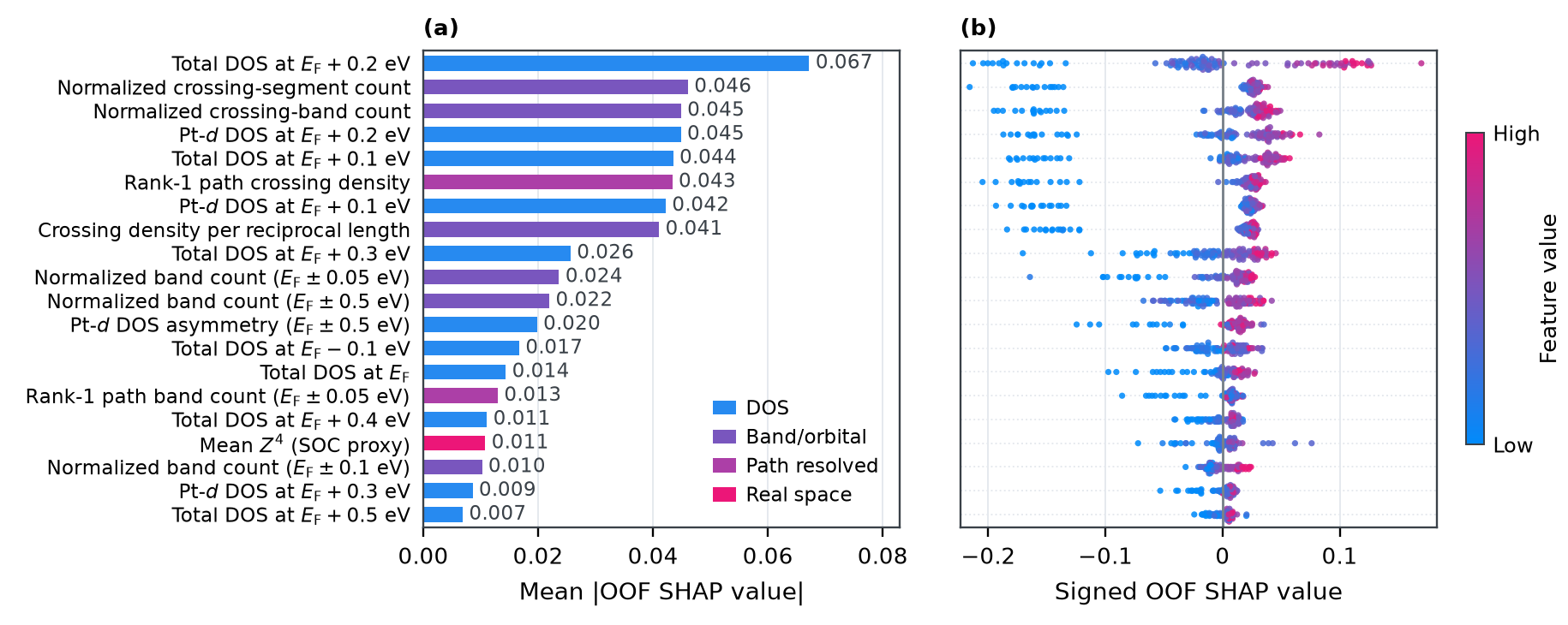}
\caption{Out-of-fold SHAP analysis of the 20 highest-ranked
descriptors. (a) Mean absolute SHAP values across crystals.
Bar colors indicate descriptor groups. (b) Signed SHAP values
for individual crystals. Point colors indicate low to high
values of each descriptor. For each crystal and descriptor,
signed attributions are averaged over five repeats before
either panel is constructed.}
\label{fig:importance}
\end{figure*}

\begin{figure*}[!t]
\centering
\includegraphics[width=0.91\textwidth]{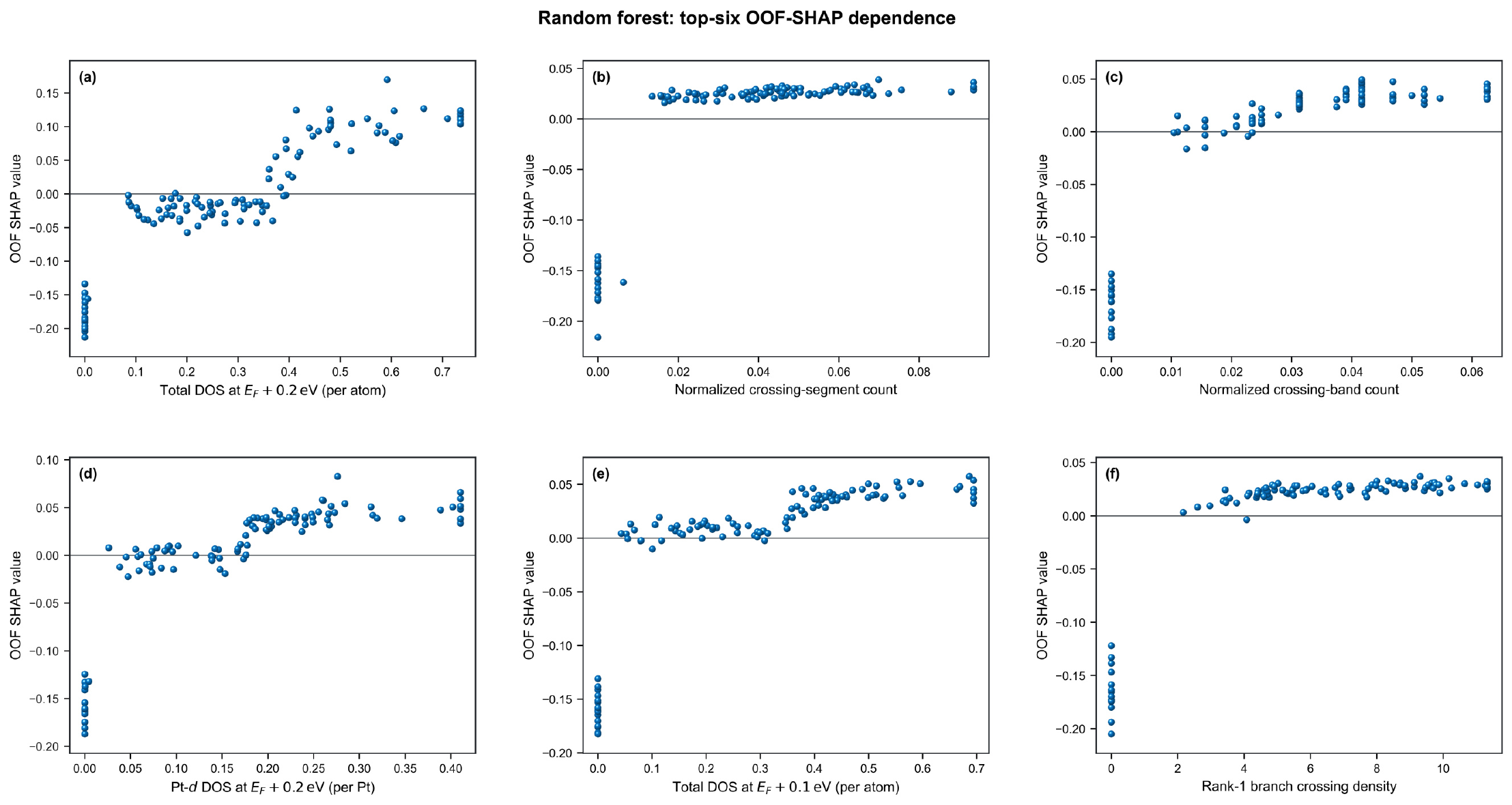}
\caption{Repeat-averaged OOF-SHAP contributions versus descriptor
value for each crystal. Panels show (a) total DOS per atom at
$E_{\mathrm F}+0.2$~eV, (b) normalized crossing-segment count,
(c) normalized crossing-band count, (d) Pt-$d$ DOS per Pt atom at
$E_{\mathrm F}+0.2$~eV, (e) total DOS per atom at
$E_{\mathrm F}+0.1$~eV, and (f) crossing density on the highest-ranked
path segment. Horizontal lines mark zero contribution.}
\label{fig:dependence}
\end{figure*}

Figure~\ref{fig:importance}(a) ranks the 20 leading descriptors by mean absolute OOF-SHAP value. The total DOS per atom at $E_{\mathrm F}+0.2$~eV ranks first, with a value of 0.067. The next five descriptors are the normalized counts of crossing
segments (0.046) and crossing bands (0.045), the Pt-$d$ DOS per Pt atom at $E_{\mathrm F}+0.2$~eV (0.045), the total DOS per atom at $E_{\mathrm F}+0.1$~eV (0.044), and the crossing density on the highest-ranked path segment (0.043). The Pt-$d$ DOS at $E_{\mathrm F}+0.1$~eV and the overall crossing density follow
at 0.042 and 0.041. The total DOS at $E_{\mathrm F}$ and the composition-based SOC proxy $\langle Z^4\rangle$ rank lower, with values of 0.014 and 0.011, respectively. The fitted model draws information from the shape of the near-Fermi spectrum
as well as the presence of crossings.

Figure~\ref{fig:importance}(b) shows how the signed attributions for these same descriptors vary among crystals. Small values of the leading DOS and crossing descriptors tend to lower the prediction. Larger values generally raise it. At a given
descriptor value, the contribution can vary with the other features of the crystal and with the fitted fold model. In particular, neighboring DOS samples and related crossing counts can share predictive information. SHAP assigns contributions to
the logarithmic output of the fitted model. The group ablations test what a retrained model can recover with a different set of inputs.

\subsection{Dependence on DOS and crossing counts}
\label{sec:dependence}
For total DOS at $\EF+0.2$~eV, very low values have strongly negative attributions [Fig.~\ref{fig:dependence}(a)]. The attributions become predominantly positive around $0.35$--$0.40$ states/(eV atom). Pt-$d$ DOS at the same energy shows a similar crossover around $0.17$--$0.20$ states/(eV Pt atom) [Fig.~\ref{fig:dependence}(d)]. Higher total DOS at $\EF+0.1$~eV also tends to raise the prediction [Fig.~\ref{fig:dependence}(e)]. These ranges describe the sampled crystals.

For the crossing descriptors, the largest change occurs between crystals with few or no detected crossings and those with an appreciable crossing count. A near-zero crossing-segment count gives a strongly negative contribution. Over much of the nonzero range, the contributions are modest and positive [Fig.~\ref{fig:dependence}(b)]. The crossing-band count and the crossing density on the highest-ranked path show a similar leveling off [Figs.~\ref{fig:dependence}(c) and \ref{fig:dependence}(f)].

\subsection{Predicting SHC from two DOS values}

To test whether the energy of the DOS samples matters, we kept the number and type
of inputs fixed. We trained random forests using only the total DOS per atom and
the Pt-$d$ DOS per Pt atom. Sampling both at $\EF$ gives $R^2=0.566$ across all
110 crystals. Sampling both at $\EF+0.2$~eV instead gives $R^2=0.819$, close to
0.844 for all 24 DOS descriptors. Among the 95 metals, the corresponding rank
correlation rises from 0.212 to 0.499 (Supplemental Table~S7). In each comparison,
the target remains the SHC at $\EF$.

Averaging each DOS channel over 0.1, 0.2, and 0.3~eV above $\EF$ gives $R^2=0.809$
and a rank correlation among metals of 0.411. The paired 95\% bootstrap interval
for the change in rank correlation relative to the single point at $\EF+0.2$~eV
spans zero ($-0.222$ to $0.049$). These comparisons use the same shuffled splits
that informed the feature analysis. They point to a useful energy range above
$\EF$ and leave the optimal sampling energy for other materials open.

\subsection{External predictions and first-principles comparisons}
\label{sec:prgapt}

\begin{figure}[!htb]
\centering
\includegraphics[width=\columnwidth]{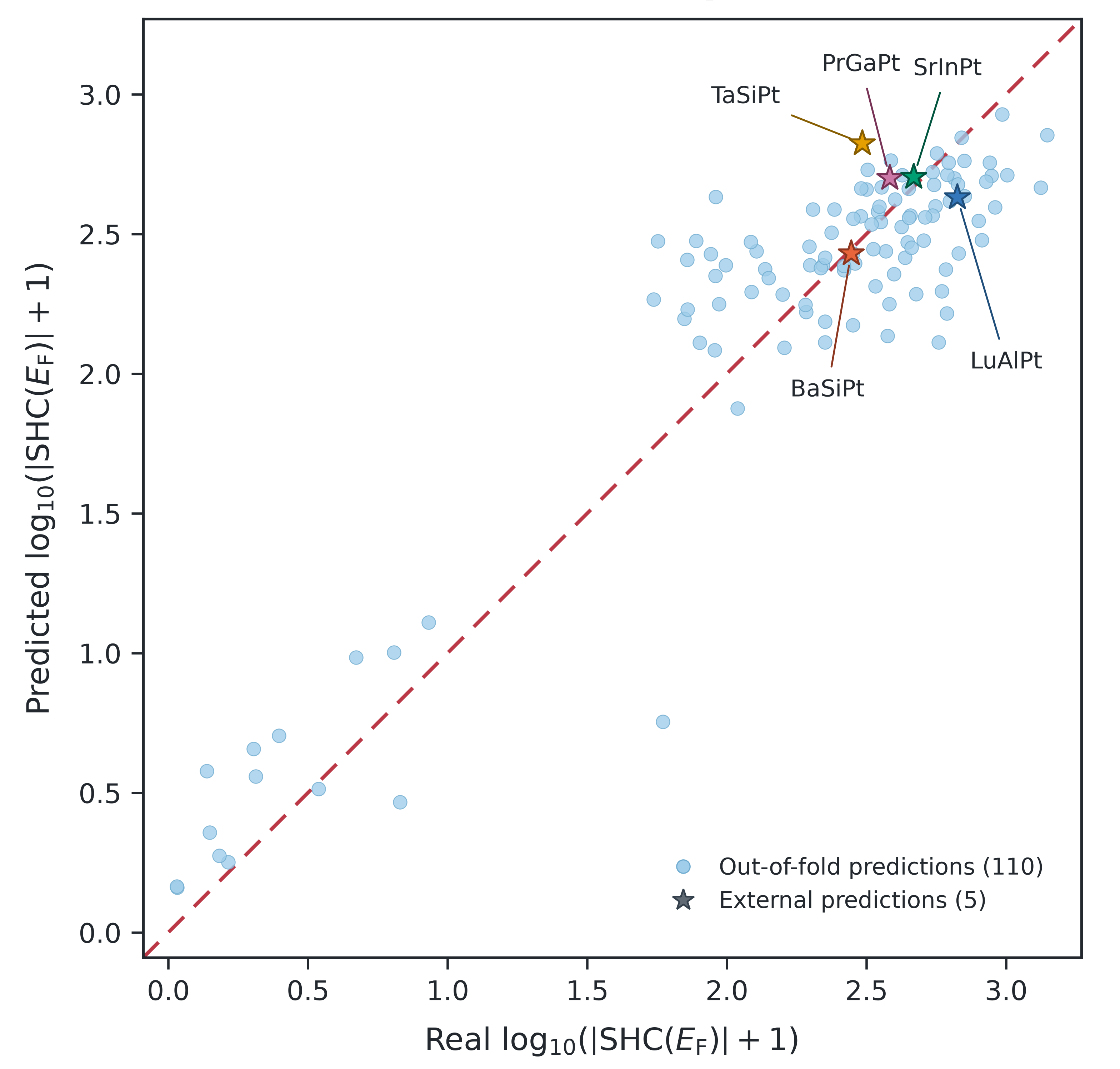}
\caption{Predicted versus reference Fermi-level SHC magnitudes on
the logarithmic target scale. Light-blue circles reproduce the
predictions averaged across repeats for the 110 crystals in
Fig.~\ref{fig:parity}. Colored stars mark five selected candidates
outside the training set, with predictions from the random forest
refitted on all 110 training crystals. The dashed line indicates parity.}
\label{fig:external-shc}
\end{figure}

We refitted the random forest on all 110 training crystals and used it
to predict Fermi-level SHC magnitudes for Pt-containing compounds
outside the training set. For follow-up calculations, we prioritized
candidates whose compositions and crystal structures resembled those
of training compounds with low out-of-fold prediction errors.
Table~\ref{tab:external-shc} lists the predicted and reference
Fermi-level SHC magnitudes for the five candidates shown in
Fig.~\ref{fig:external-shc}. The reference values for TaSiPt, LuAlPt,
PrGaPt, and SrInPt were obtained from our SOC-inclusive DFT and
Wannier calculations. For BaSiPt, the reference SHC magnitude of
$277.60\,(\hbar/e)\,\mathrm{S\,cm^{-1}}$ was taken from the SHC database of Zhang \textit{et al.}~\cite{zhang2021}.

\begin{table}[!htb]
\centering
\caption{Predicted and reference Fermi-level SHC magnitudes for
Pt-containing crystals outside the training set. The table shows the
five comparisons with the smallest absolute logarithmic errors
$|\Delta y|$ among the six evaluated candidates, ordered by decreasing
$|\Delta y|$. Both SHC columns report the magnitude of the largest
tensor component in $(\hbar/e)\,\mathrm{S\,cm^{-1}}$.}
\label{tab:external-shc}
\begingroup
\small
\setlength{\tabcolsep}{2.5pt}
\begin{tabular*}{\columnwidth}{@{\extracolsep{\fill}}llcrrr@{}}
\toprule
MP ID & Formula & \shortstack{Space\\group} & \shortstack{Predicted\\SHC} & \shortstack{Reference\\SHC}
& $|\Delta y|$ \\
\midrule
mp-1208554 & TaSiPt & 62  & 667.46 & 304.26 & 0.340 \\
mp-1102691 & LuAlPt & 62  & 427.45 & 666.99 & 0.193 \\
mp-1101824 & PrGaPt & 62  & 501.36 & 382.31 & 0.117 \\
mp-22284   & SrInPt & 62  & 505.01 & 465.63 & 0.035 \\
mp-1101912 & BaSiPt & 198 & 268.78 & 277.60 & 0.014 \\
\bottomrule
\end{tabular*}
\endgroup
\end{table}

LuAlPt and TaSiPt fall on opposite sides of the parity line in
Fig.~\ref{fig:external-shc}. For LuAlPt, the predicted and
calculated magnitudes are $427.45$ and
$666.99\,(\hbar/e)\,\mathrm{S\,cm^{-1}}$, respectively. For
TaSiPt, the corresponding values are $667.46$ and
$304.26\,(\hbar/e)\,\mathrm{S\,cm^{-1}}$. The first-principles
results reverse the predicted order of these two candidates.
SrInPt and BaSiPt lie closer to the parity line in
Fig.~\ref{fig:external-shc}, with absolute errors of 0.035 and 0.014,
respectively, on the logarithmic target scale.

For PrGaPt, the model predicted a Fermi-level SHC magnitude of
$501.36\,(\hbar/e)\,\mathrm{S\,cm^{-1}}$. The first-principles
reference on the $144^3$ mesh was
$382.31\,(\hbar/e)\,\mathrm{S\,cm^{-1}}$. The absolute error on
the logarithmic target scale was 0.117.

Figure~\ref{fig:prgapt-soc-shc}(a) shows how SOC changes the
near-Fermi electronic structure of PrGaPt. At a selected point
along $Y$--$\Gamma$, SOC increases the separation of neighboring
bands from about 9 to 185~meV. Changes in interband energy
separations and state mixing can modify the spin Berry curvature
that determines the intrinsic SHC~\cite{guo2008}.

Figure~\ref{fig:prgapt-soc-shc}(b) shows the six symmetry-allowed SHC
components from a separate $120^3$ energy scan. At $E_{\mathrm F}$,
$\sigma_{xy}^{z}$ has the largest magnitude, with a value of
$378.09\,(\hbar/e)\,\mathrm{S\,cm^{-1}}$. At
$E_{\mathrm F}-0.22$~eV, $\sigma_{yz}^{x}$ becomes the
largest component in magnitude, reaching
$709.53\,(\hbar/e)\,\mathrm{S\,cm^{-1}}$.

The Wannier band comparison and the SHC mesh convergence check
are reported in the Supplemental Material, together with the band structures with and without SOC and the energy-dependent SHC of TaSiPt, LuAlPt, and SrInPt.

\par
\onecolumngrid
\noindent
\begin{minipage}{\textwidth}
\makeatletter
\def\@captype{figure}
\makeatother
\centering
\includegraphics[width=0.94\textwidth]{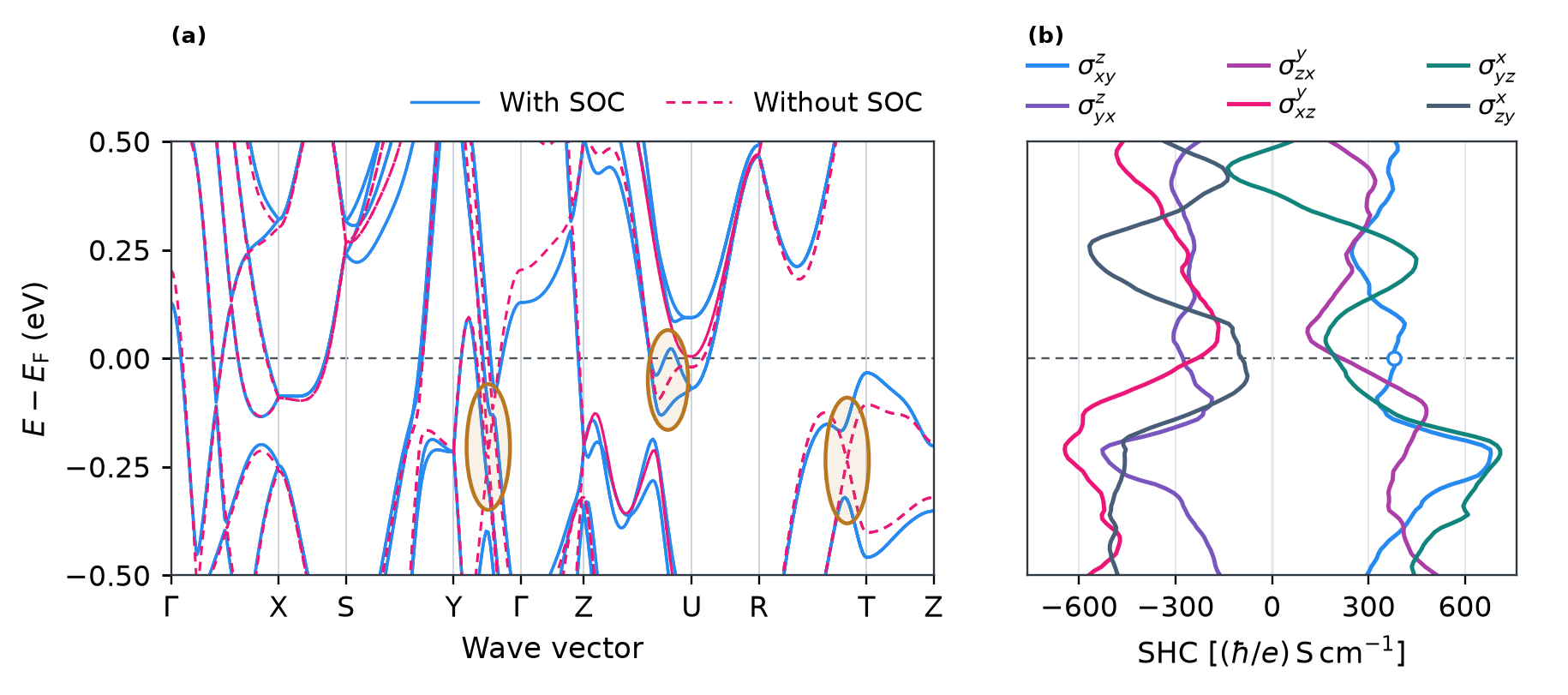}
\caption{Electronic bands and intrinsic SHC of orthorhombic PrGaPt.
(a) DFT bands with SOC (blue solid lines) and without SOC (magenta
dashed lines), referenced to their respective self-consistent Fermi
energies. The ellipses mark selected regions of increased band
separation with SOC. (b) Energy dependence of the six symmetry-allowed
SHC components with SOC on a $120^3$ mesh at a Lorentzian broadening
of 50~meV. The open circle marks $\sigma_{xy}^{z}$ at the unshifted
Fermi level.}
\label{fig:prgapt-soc-shc}
\end{minipage}\par
\medskip
\twocolumngrid
\raggedbottom

\subsection{Physical interpretation and scope}
\label{sec:physical}

The DOS measures the number of states available near $\EF$. The spin Berry
curvature also depends on whether states lie close in energy at the same wave
vector and on the spin-current and velocity matrix elements connecting
them~\cite{guo2008,tanaka2008}. A comparison within a common structural prototype
illustrates the resulting ambiguity. We found 20 pairs of metals with the same
prototype and space group for which both DOS values at $\EF+0.2$~eV agree within
10\% of their respective pairwise means. CaAlPt and SrSnPt show the largest
difference in SHC among these pairs (Supplemental Fig.~S6). Their reference
magnitudes are $1006.65$ and $423.19\,(\hbar/e)\,\mathrm{S\,cm^{-1}}$,
respectively. Resolving the microscopic origin of this difference would require a
momentum-resolved analysis of the signed contributions.

The external comparisons in Sec.~\ref{sec:prgapt} concern compounds chosen for
their similarity to well-predicted training crystals. Table~\ref{tab:external-shc}
reports the five smallest errors among six evaluations. This selection limits the
conclusions we can draw about ranking an unselected set of new compounds.

\section{Conclusions}
\label{sec:conclusions}

The predictive value of the total and Pt-$d$ DOS depends strongly on the sampling
energy. Moving the two DOS samples from the Fermi level to 0.2~eV above it raises
$R^2$ from 0.566 to 0.819 for the same logarithmic target. The full set of 63
descriptors gives $R^2=0.863$. The similar performance of a three-point average
above the Fermi level suggests that the useful information extends over a range of
energies.

The value of these descriptors depends on the screening objective. When entire
structural prototypes are held out, the full model gives a higher overall rank
correlation for the 95 metals, while the 24-descriptor DOS model recovers more of
the ten largest responses in its top ten. Even within a single structural
prototype, CaAlPt and SrSnPt differ in SHC by a factor of 2.38 despite agreeing
within 10\% in both DOS values at $\EF+0.2$~eV.

For selected compounds outside the training set, explicit SOC calculations place
LuAlPt above TaSiPt in SHC magnitude, reversing the full model's ordering. In
PrGaPt, the dominant component changes from $\sigma_{xy}^{z}$ at $\EF$ to
$\sigma_{yz}^{x}$ at $\EF-0.22$~eV. Conventional DOS data can thus help prioritize
compounds for the tensor calculations needed to establish which spin current
dominates and how it varies with energy.

\begin{acknowledgments}
This work was supported by the National Natural Science Foundation of China (Grants No. 52501308 and No. U24A2040), the Key Technology Research and Development Program of Shandong Province (No. 2025CXGX010406), the Natural Science Foundation of Shandong Province (No. ZR2025QC1106), Taishan Scholar Young Program of Shandong Province (No. tsqn202507045), and Xiaomi Young Talents Program.
\end{acknowledgments}

\section*{Data Availability}
The machine-learning code used in this study is available in the
GitHub repository cited in Ref.~\cite{ptshc-code}.
\bibliography{references,prgapt_refs,methods_references}
\end{document}


\title{{\large Supplementary Material}\texorpdfstring{\\[4pt]}{\space}%
Interpretable prediction of intrinsic spin Hall conductivity in 
Pt-containing~crystals~using~structural~and~electronic~descriptors}

\author{Ziyuan Yu}
\affiliation{Key Laboratory for Liquid--Solid Structural Evolution and Processing of Materials, Ministry of Education, Shandong University, Jinan 250061, China}

\author{Lei Shen}
\email{shenlei@nus.edu.sg}
\affiliation{Department of Mechanical Engineering, National University of Singapore, 9 Engineering Drive 1, Singapore 117575, Republic of Singapore}

\author{Ying Zhang}
\affiliation{Department of Mechanical Engineering, National University of Singapore, 9 Engineering Drive 1, Singapore 117575, Republic of Singapore}

\author{Yao Liu}
\email{liuyao@sdu.edu.cn}
\affiliation{Key Laboratory for Liquid--Solid Structural Evolution and Processing of Materials, Ministry of Education, Shandong University, Jinan 250061, China}
\affiliation{Shandong Key Laboratory of Metamaterial and Electromagnetic Manipulation Technology, Jinan 250061, China}

\author{Lishu Zhang}
\email{lishu.zhang@sdu.edu.cn}
\affiliation{Key Laboratory for Liquid--Solid Structural Evolution and Processing of Materials, Ministry of Education, Shandong University, Jinan 250061, China}

\maketitle
\thispagestyle{plain}

\section{Dataset construction and descriptor definitions}\label{sec:data}
The regression cohort contains 110 Pt-containing crystals. Fermi-level intrinsic spin Hall conductivity (SHC) tensors come from the database of Zhang \emph{et al.}~\cite{shcdb}. Conventional electronic-structure descriptors come from Materials Project calculations without spin--orbit coupling (SOC). For material $m$, the target and its inverse are
\begin{equation}
 s_m=\max_{i,j,k}|\sigma^k_{ij,m}(\EF)|,\qquad y_m=\log_{10}(1+s_m/\su),\qquad
 \widehat{s}_m=\su(10^{\widehat y_m}-1),\qquad \su=(\hbar/e)\,\mathrm{S\,cm^{-1}}.
\end{equation}
Here $i$ is the spin-current direction, $j$ the electric-field direction, and $k$ the spin polarization. The maximum refers to the axes of the reference tensor.

\begin{table}[!ht]
\centering\small
\caption{Construction and coverage of the regression cohort. Enter the actual matching and exclusion counts.}\label{tab:cohort}
\begin{tabular*}{\linewidth}{@{\extracolsep{\fill}}lr@{}}
\toprule Selection step or subset & Crystals \\
\midrule
Metallic cases & 95 \\
Gapped cases & 15 \\
Ambiguous cases & 0 \\
\bottomrule
\end{tabular*}
\end{table}

The record-matching rule is Each retained crystal is indexed by its Materials Project identifier.
The regression target was computed from the largest absolute component
of the available reference Fermi-level SHC tensor. Record the reference axes, a signed dominant component, and the source identifier in \matfile.

The 63 predictors are organized into four groups (main-text Table~I).
The 14 real-space descriptors characterize composition, atomic
properties, crystal symmetry, volume, and the local Pt environment.
The 20 band and orbital descriptors summarize Fermi-level crossings,
near-Fermi band counts and separations, band slopes, high-symmetry-point
states, and Pt-$d$ and non-Pt-$p$ orbital weights. The 24 DOS
descriptors include 11 samples each of the total and Pt-$d$ DOS, the
Pt-$d$ fraction at the Fermi level, and the DOS asymmetry about the
Fermi level. The five path-resolved descriptors summarize the most
active high-symmetry path segments. Total DOS is per atom and Pt-$d$ DOS is per Pt atom. The energy grid spans $\EF-0.5$ to $\EF+0.5$ eV in 0.1 eV steps.

{\small
Band descriptors used the stored Materials Project paths. Global crossings
were counted when adjacent energies relative to $E_{\mathrm F}$ had a
nonpositive product and the path step exceeded $10^{-10}\,\mathrm{\AA}^{-1}$.
Crossing counts were normalized by the band count, valid step count, or
path length, depending on the descriptor. The branch analysis excluded
pairs with both energies within $10^{-12}$ eV of $E_{\mathrm F}$ and
resolved ties by path order. DOS values were linearly interpolated, and
missing descriptors were imputed using training-fold medians.
\par}

\clearpage
\section{Cross-validation, baselines and paired ablations}\label{sec:cv}
The reported protocol used five shuffled outer folds, five repeats, and four inner folds for tuning (master seed 20260908). Preprocessing and tuning were fitted within training folds. Each crystal received five out-of-fold (OOF) predictions. The main-text scores use their mean on the logarithmic scale, $\overline{\widehat y}_m=\frac15\sum_r\widehat y_m^{(r)}$.

\paragraph*{Preprocessing and model selection.}
Infinite and undefined descriptor values were imputed using
training-fold medians. Physically meaningful zeros in crossing counts
and DOS were retained. Ridge regression, partial least squares (PLS),
$k$-nearest neighbors, and radial-basis-function support vector
regression used training-fold standardization. The tree-based models
used unscaled inputs. The baseline predicted the training-fold mean.

We used grid search for ridge regression and PLS and randomized search
with 14 draws for the other fitted regressors. Hyperparameters were
selected by inner-fold RMSE. The random-forest search included 300,
500, and 700 trees, square-root feature sampling or sampling fractions
from 0.25 to 1.00, leaf sizes from 1 to 10 samples, maximum depths from
5 to 16 or unrestricted depth, and fits with and without bootstrap
sampling.

\paragraph*{Paired ablation and SHAP aggregation.}
We evaluated ten feature settings, comprising the full model, four
single-group models, four models each omitting one group, and a
combination of real-space and band/orbital descriptors. Each setting
was tuned independently using the same splits and search budgets.
For each of 10{,}000 paired bootstrap resamples, we drew 110 crystals
with replacement and used the same crystal indices for both models.
The 2.5th and 97.5th percentiles gave 95\% intervals for differences
in $R^2$, MAE, and RMSE conditional on the fitted OOF predictions.

For each crystal, we averaged the five signed SHAP attribution
vectors and their expected model outputs. We checked that their sum
reproduced the mean OOF prediction.
\begin{table}[!ht]
\centering\small
\caption{Full random-forest performance on the 110 crystals. Each repeat is scored once across its five held-out folds. MAE and RMSE are in units of the logarithmic target.}\label{tab:repeats}
\begin{tabular*}{.94\linewidth}{@{\extracolsep{\fill}}lrrr@{}}
\toprule Predictions used for scoring & $R^2$ & MAE & RMSE \\
\midrule
Repeat 1 & 0.8540 & 0.2281 & 0.2954 \\
Repeat 2 & 0.8618 & 0.2205 & 0.2875 \\
Repeat 3 & 0.8635 & 0.2222 & 0.2856 \\
Repeat 4 & 0.8516 & 0.2343 & 0.2979 \\
Repeat 5 & 0.8447 & 0.2342 & 0.3047 \\
Mean and SD of the five repeat scores
  & $0.8551 \pm 0.0077$ & $0.2278 \pm 0.0065$ & $0.2942 \pm 0.0078$ \\
Five predictions averaged per crystal (main-text Fig.~2) & 0.863 & 0.223 & 0.286\\
\bottomrule
\end{tabular*}
\end{table}

\begin{table}[!ht]
\centering\small
\caption{Paired ablations on the same materials. Report percentile 95\% intervals from 10,000 paired material resamples, conditional on the fitted OOF predictions. Differences use model A minus model B. The $R^2$ point differences follow main-text Fig.~3.}\label{tab:ablation}
\begingroup
\newcommand{\SthreeStat}[2]{%
  \begin{tabular}[c]{@{}c@{}}
    $#1$ \\[2pt]
    {\footnotesize $#2$}
  \end{tabular}%
}
\begin{tabular*}{\linewidth}{@{\extracolsep{\fill}}lccc@{}}
\toprule
Model A / model B
  & $\Delta R^2$ & $\Delta\mathrm{MAE}$ & $\Delta\mathrm{RMSE}$ \\
\midrule
Full / composition and structure only
  & \SthreeStat{+0.480}{[0.3067,\,0.7313]}
  & \SthreeStat{-0.2263}{[-0.3027,\,-0.1538]}
  & \SthreeStat{-0.3215}{[-0.4315,\,-0.2082]} \\
\addlinespace[5pt]
Full / DOS only
  & \SthreeStat{+0.019}{[0.0029,\,0.0406]}
  & \SthreeStat{-0.0182}{[-0.0339,\,-0.0025]}
  & \SthreeStat{-0.0195}{[-0.0362,\,-0.0030]} \\
\addlinespace[5pt]
Full / all descriptors except DOS
  & \SthreeStat{+0.019}{[-0.0035,\,0.0491]}
  & \SthreeStat{-0.0121}{[-0.0334,\,0.0094]}
  & \SthreeStat{-0.0193}{[-0.0421,\,0.0035]} \\
\addlinespace[5pt]
Full / all descriptors except path-resolved
  & \SthreeStat{+0.001}{[-0.0034,\,0.0070]}
  & \SthreeStat{-0.0028}{[-0.0076,\,0.0022]}
  & \SthreeStat{-0.0018}{[-0.0066,\,0.0035]} \\
\bottomrule
\end{tabular*}
\endgroup
\end{table}

\begin{table}[!ht]
\centering\small
\caption{Candidate estimators under the same outer splits, target and scoring convention.}\label{tab:estimators}
\begin{tabular*}{.94\linewidth}{@{\extracolsep{\fill}}lrrr@{}}
\toprule Estimator & $R^2$ & MAE & RMSE\\
\midrule
Training-fold mean
  & $-0.0188$ & 0.5681 & 0.7804 \\
Ridge / partial least squares
  & 0.7371 / 0.7192 & 0.3070 / 0.3193 & 0.3964 / 0.4097 \\
$k$-nearest neighbors / RBF support vector regression
  & 0.8750 / 0.8041 & 0.2155 / 0.2623 & 0.2734 / 0.3422 \\
Extra trees / gradient boosting
  & 0.8600 / 0.8443 & 0.2266 / 0.2364 & 0.2892 / 0.3050 \\
Histogram-based gradient boosting
  & 0.8454 & 0.2374 & 0.3040 \\
Random forest (main-text Fig.~2) & 0.863 & 0.223 & 0.286\\
\bottomrule
\end{tabular*}
\end{table}

The random forest was selected for interpretation because it captures
nonlinear relationships and feature interactions, supports fold-wise
TreeSHAP analysis, and provides a common estimator for the feature-group
ablations. Its out-of-fold accuracy was comparable to that of the
$k$-nearest-neighbor model. Hyperparameters were tuned separately within
each outer training fold. The final refit on all 110 materials used 500
trees, bootstrap sampling, a maximum depth of 16, a minimum of two
samples per split and per leaf, and 25\% of the descriptors as candidates
at each split.

The random-forest cross-validation and TreeSHAP analyses used Python
3.13.5, NumPy 2.1.3, pandas 2.2.3, SciPy 1.15.3, scikit-learn 1.6.1,
SHAP 0.52.0, and joblib 1.4.2. For the external candidate predictions,
we refitted the random forest on all 110 training crystals using
scikit-learn 1.9.1 and a random seed of 20262134. The accompanying repository archives the out-of-fold prediction, repeat index, and outer-fold assignment for each held-out material in each repeat.

\section{Ranking within metals and transfer across prototypes}\label{sec:ranking}
Metallicity was assigned using the metallicity flag in the Materials Project band-structure export
(95 metallic crystals with zero sampled gaps and 15 gapped crystals
with positive sampled gaps), independently of the SHC labels. 
Structural prototype groups were defined as connected components of
pairwise anonymous matches between primitive, Niggli-reduced structures
rescaled to a common volume using pymatgen's \texttt{StructureMatcher}.
The fractional lattice-length tolerance was 0.20, the site-displacement
tolerance was 0.30 in units of the average free length per site, and the
angular tolerance was $5^\circ$. This procedure yielded 52 prototype groups. We held out complete prototype groups
in five repeats of five-fold outer cross-validation and used four-fold
grouped cross-validation within each outer training set to tune
hyperparameters.

\begin{table}[!ht]
\centering\small
\caption{Screening performance on held-out materials in the indicated evaluation subset. $\rho$ is Spearman rank correlation. Physical MAE is computed after the inverse transform, in units of $\su$. Top-$k$ hits count the overlap of the predicted and reference top-$k$ lists.}\label{tab:ranking}
\begin{tabular*}{\linewidth}{@{\extracolsep{\fill}}llrrrr@{}}
\toprule Split and model & Subset & $N$ & $\rho$ & Physical MAE & Top-$k$ hits\\
\midrule
Shuffled, full model & All & 110 & 0.746 & 141.61 & 3/10 \\
Shuffled, $E_g$ and $D(E_F)$ baseline & Metals & 95 & 0.255 & 221.23 & 0/10 \\
Shuffled, DOS only & Metals & 95 & 0.584 & 170.33 & 4/10 \\
Shuffled, full model & Metals & 95 & 0.608 & 163.11 & 3/10 \\
Prototype-held-out, DOS only & Metals & 95 & 0.505 & 186.10 & 6/10 \\
Prototype-held-out, full model & Metals & 95 & 0.541 & 187.13 & 4/10 \\
\bottomrule
\end{tabular*}
\end{table}

For each crystal, we averaged the five out-of-fold predictions on the
logarithmic scale before converting them to physical units. All models
were fitted on the training portion of each outer split of the
110-crystal cohort and evaluated on the subset indicated in the table.
We used $k=10$ for the ranking analysis and broke ties by lexicographic
order of the archived crystal identifiers.

\clearpage
\begin{figure}[!ht]
\centering
\includegraphics[width=\linewidth]{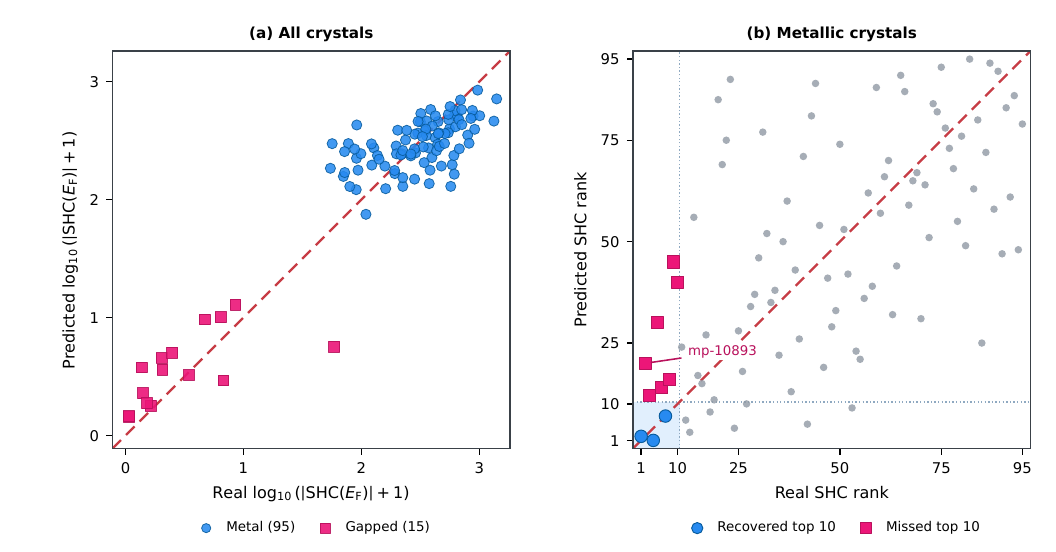}
\caption{Out-of-fold predictions from the full random forest under shuffled cross-validation. (a) Predicted versus reference SHC on the logarithmic scale, with crystals distinguished by electronic class. (b) Predicted versus reference SHC ranks for the 95 metallic crystals. Rank 1 denotes the largest SHC magnitude. The markers distinguish
reference top-ten crystals recovered or missed by the predicted top ten.}\label{fig:ranking}
\end{figure}

\section{External candidate predictions and PrGaPt reference calculation}\label{sec:sym}
\noindent For the external predictions, we refitted the random forest on all
110 training crystals using the same 63 descriptors. We used
scikit-learn 1.9.1 with a random seed of 20262134. PrGaPt was outside
the training set, which included the related compounds LaGaPt,
YGaPt, and ScGaPt.
PrGaPt electronic structure.\enspace
We used the fixed 12-atom orthorhombic Materials Project structure
(mp-1101824), with Cartesian cell lengths of 4.51950, 7.25188,
and 7.71418~\AA{} along $x$, $y$, and $z$, respectively.
The SOC calculations used VASP~6.5.1, the PBE functional, and the
Pr\_3, Ga\_d, and Pt PAW potentials
\cite{kresse1996vasp,perdew1996pbe,kresse1999paw}.
The plane-wave cutoff was 520~eV. The self-consistent calculation
used a $\Gamma$-centered $10\times6\times6$ mesh, Gaussian smearing
of 0.10~eV, and a total-energy tolerance of $10^{-7}$~eV.
All initial magnetic moments were zero, and the final net moment
was below $10^{-6}\,\mu_{\mathrm B}$ per cell. The Pr\_3 potential
treats localized Pr $4f$ electrons as core states.

\noindent Wannier interpolation and SHC integration.\enspace
We constructed 120 spinor Wannier functions from 168 bands on the
same mesh using Wannier90~3.1.0~\cite{pizzi2020wannier}, with
Pr-$d$, Ga-$s,p$, and Pt-$s,d$ trial orbitals. The frozen window
was $E_{\mathrm F}\pm2.0$~eV. The outer window was
$-29.73041$ to $10.90687$~eV, with $E_{\mathrm F}=6.4680$~eV.
With a mixing ratio of 0.65, disentanglement converged after
5{,}241 iterations~\cite{souza2001wannier}. The relative change
in the gauge-invariant spread was below $10^{-10}$ for five
consecutive iterations, and the final gauge-invariant spread was
$255.976\,\text{\AA}^{2}$. Localization reached the 2{,}000-iteration
limit with a total spread of $365.099\,\text{\AA}^{2}$.
The final spread change was $9.89\times10^{-5}\,\text{\AA}^{2}$,
above the requested tolerance of $10^{-6}\,\text{\AA}^{2}$.

We compared the Wannier and SOC-DFT energies at 354 points along
the same high-symmetry path. At each point, distinct Wannier
energies were matched to the VASP energies in energy order by
minimizing the sum of squared differences within each comparison
window. The RMS deviation within $E_{\mathrm F}\pm0.5$~eV was
1.78~meV. We evaluated the zero-temperature, zero-frequency
SHC with the Qiao formulation in WannierBerri~26.11
\cite{qiao2018shc,tsirkin2021wannierberri}. All 27 tensor
components were integrated on $120^3$ and $144^3$ meshes using
the same Wannier Hamiltonian, Fermi energy, and Lorentzian
broadening of 0.05~eV.

\begin{figure}[!htb]
\centering
\includegraphics[width=\linewidth]{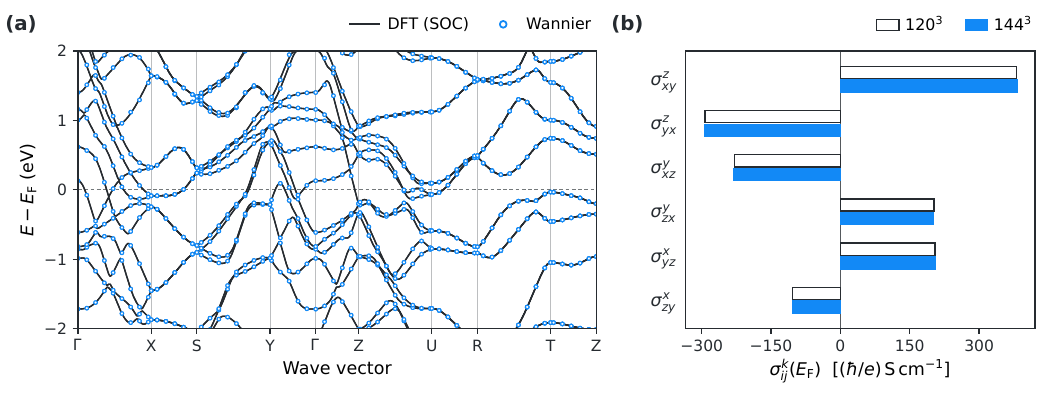}
\caption{Wannier interpolation and SHC mesh convergence for
orthorhombic PrGaPt. (a) SOC-DFT bands (black lines) and
Wannier-interpolated energies (blue open circles) along the same
high-symmetry path. Energies are relative to $E_{\mathrm F}$.
(b) The six symmetry-allowed SHC components at $E_{\mathrm F}$
on the $120^3$ (open bars) and $144^3$ (filled bars) integration
meshes, with a Lorentzian broadening of 50~meV.}
\label{fig:si-prgapt-validation}
\end{figure}

Figure~\ref{fig:si-prgapt-validation} shows the Wannier band comparison
and the Fermi-level mesh check. Table~\ref{tab:prgapt-mesh} reports
the relative differences between the two meshes. The dominant component
is $\sigma_{xy}^{z}$ on both meshes, and all six symmetry-allowed
components change by less than $1.15\%$ upon mesh refinement.

\begin{figure}[!p]
\centering
\includegraphics[width=0.94\linewidth]{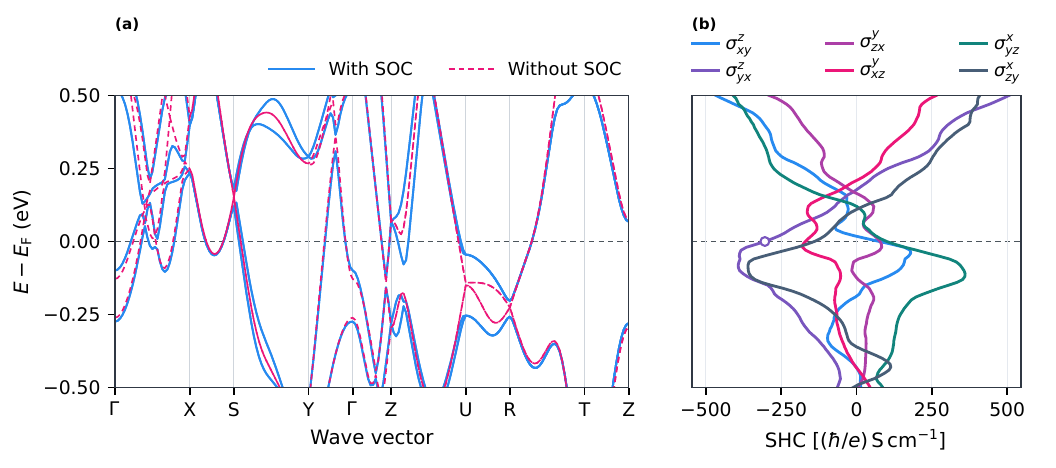}
\caption{Electronic bands and intrinsic SHC of TaSiPt.}
\label{fig:tasipt-soc-shc}
\smallskip
\includegraphics[width=0.94\linewidth]{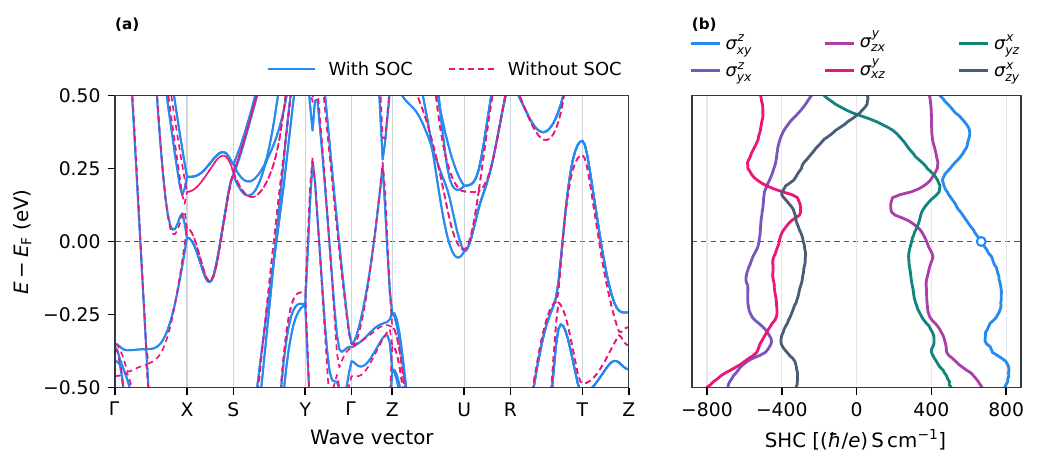}
\caption{Electronic bands and intrinsic SHC of LuAlPt.}
\label{fig:lualpt-soc-shc}
\smallskip
\includegraphics[width=0.94\linewidth]{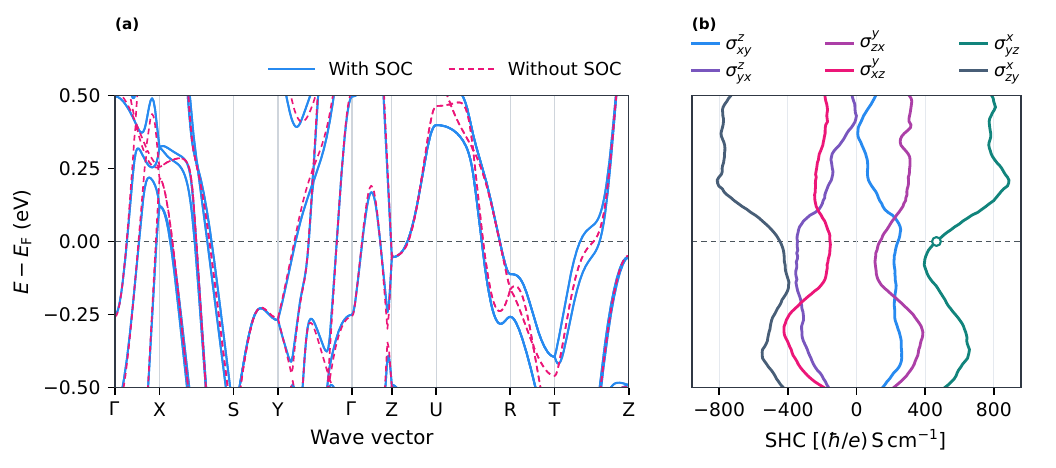}
\caption{Electronic bands and intrinsic SHC of SrInPt.}
\label{fig:srinpt-soc-shc}
\end{figure}

\begin{table}[!htb]
\centering
\caption{Fermi-level SHC of PrGaPt for the six symmetry-allowed
components, in $(\hbar/e)\,\mathrm{S\,cm^{-1}}$. The relative mesh
difference is $\delta=100|\sigma_{144}-\sigma_{120}|/|\sigma_{144}|$.}
\label{tab:prgapt-mesh}
\begin{tabular}{lrrr}
\toprule
Component & $120^3$ & $144^3$ & $\delta$ (\%) \\
\midrule
$\sigma_{xy}^{z}$ & $ 381.52$ & $ 382.31$ & 0.206 \\
$\sigma_{xz}^{y}$ & $-229.16$ & $-231.41$ & 0.972 \\
$\sigma_{yx}^{z}$ & $-292.94$ & $-293.33$ & 0.136 \\
$\sigma_{yz}^{x}$ & $ 205.00$ & $ 205.60$ & 0.291 \\
$\sigma_{zx}^{y}$ & $ 202.70$ & $ 201.99$ & 0.353 \\
$\sigma_{zy}^{x}$ & $-103.72$ & $-102.55$ & 1.148 \\
\bottomrule
\end{tabular}
\end{table}
Figures~\ref{fig:tasipt-soc-shc}--\ref{fig:srinpt-soc-shc}
show the electronic bands and intrinsic SHC of three additional
candidates. In panel (a) of each figure, the blue solid lines and
magenta dashed lines show DFT bands with and without SOC,
respectively, along the same high-symmetry path. The two sets of
bands are referenced to their respective self-consistent Fermi
energies. Panel (b) shows six signed SHC tensor components
as functions of energy. The open circle marks the component
with the largest magnitude at $E_{\mathrm F}$ among those shown.The dominant component at $E_{\mathrm F}$ differs among the three
candidates. Among the six components shown, the largest in magnitude
is $\sigma_{yx}^{z}=-304.26$ for TaSiPt, $\sigma_{xy}^{z}= 666.99$ for LuAlPt, and
$\sigma_{yz}^{x}= 465.63$ for SrInPt, all in $(\hbar/e)\,\mathrm{S\,cm^{-1}}$.

\clearpage

\section{Robustness and physical interpretation of the DOS descriptors}\label{sec:dos}
Main-text Figs.~4--6 identify total DOS at $\EF+0.2$ eV, Pt-$d$ spectral weight, and the number of Fermi-level crossings as leading held-out attributions. We tested whether averaging the total and Pt-$d$ DOS over three near-Fermi energies preserves predictive performance and ranking.
\begin{equation}
 \overline{D}_{+}=\tfrac13\big[D(\EF+0.1\,{\rm eV})+D(\EF+0.2\,{\rm eV})+D(\EF+0.3\,{\rm eV})\big].
\end{equation}
\begin{table}[!ht]
\centering\small
\caption{Sensitivity to energy sampling under identical splits. The three reduced models use the total and Pt-$d$ DOS channels at the indicated energies. }\label{tab:dos}
\begin{tabular*}{\linewidth}{@{\extracolsep{\fill}}lrrr@{}}
\toprule Input representation & All-crystal $R^2$ & Metallic-subset $\rho$ & Top-$k$ hits in metals\\
\midrule
Two DOS values at $E_{\mathrm{F}}$ & 0.566 & 0.212 & 0/10 \\
Two DOS values at $E_{\mathrm{F}}+0.2$~eV & 0.819 & 0.499 & 5/10 \\
Two window means $\overline{D}_{+}$ & 0.809 & 0.411 & 4/10 \\
All 24 DOS descriptors & 0.844 & 0.584 & 4/10 \\
\bottomrule
\end{tabular*}
\end{table}

Among the three two-input models, sampling at $E_{\mathrm{F}}+0.2$~eV
gave the highest all-crystal $R^2$ and the highest Spearman correlation
within the metallic subset. Replacing those two values with their
three-point means changed the metallic-subset Spearman correlation by
$-0.088$ (95\% paired bootstrap interval: $[-0.222,\,0.049]$),
based on 10,000 resamples of the 95 metallic crystals using the
repeat-averaged out-of-fold predictions.

To illustrate variation in SHC at similar sampled DOS values, we
identified metallic pairs sharing the same structural prototype and
space group for which both DOS descriptors at
$E_{\mathrm{F}}+0.2$~eV differed by at most 10\% relative to their
respective pairwise means. Among the 20 eligible pairs, CaAlPt
(\texttt{mp-1102631}) and SrSnPt (\texttt{mp-20001}), both in space
group No.~62, showed the largest difference in reference Fermi-level
SHC. Their reference magnitudes were $1006.65$ and
$423.19\,(\hbar/e)\,\mathrm{S\,cm^{-1}}$, respectively.

\begin{figure}[!ht]
\centering
\includegraphics[width=\linewidth]{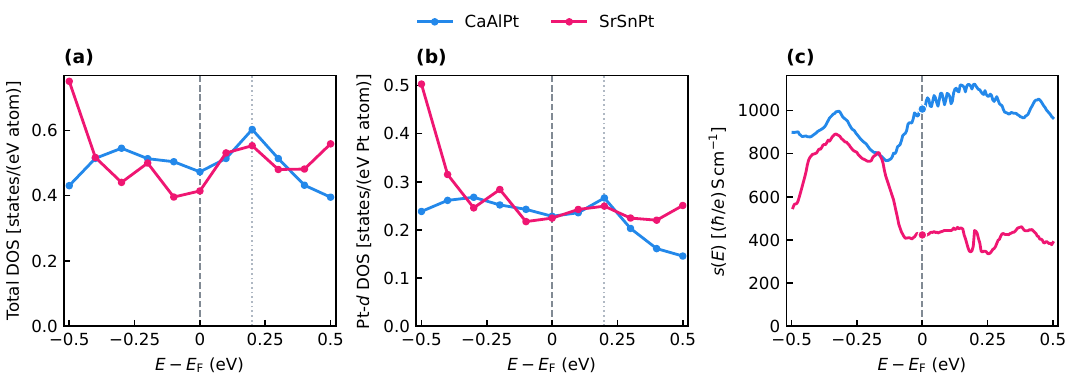}
\caption{DOS and reference SHC of CaAlPt and SrSnPt. (a) Total DOS per
atom and (b) Pt-$d$ DOS per Pt atom at the sampled energies. The dotted
lines mark $E_{\mathrm{F}}+0.2$~eV. (c) Reference SHC magnitude
$s(E)=\max_{i,j,k}|\sigma_{ij}^{k}(E)|$. The circles mark the values
at the Fermi level.}
\label{fig:mechanism}
\end{figure}